\documentclass[conference]{IEEEtran}
\IEEEoverridecommandlockouts
\usepackage{cite}
\usepackage{amsmath,amssymb}
\usepackage{graphicx}
\usepackage{booktabs}
\usepackage{array}
\usepackage[table]{xcolor}
\usepackage[hyphens]{url}
\usepackage{microtype}
\usepackage{balance}

\begin{document}
\bstctlcite{IEEEexample:BSTcontrol}

\title{Breaking the Loop: A Cross-Layer Security Evaluation of Spiking UAV Autonomy}

% \author{\IEEEauthorblockN{Anonymous Author}
% \IEEEauthorblockA{\textit{Affiliation withheld for double-blind review}}}

% Camera-ready author block: comment out the anonymous block above and uncomment this one.
\author{
  \IEEEauthorblockN{
    Jamal Uddin Tanvin\IEEEauthorrefmark{1},
    Ahad Bin Islam Shoeb\IEEEauthorrefmark{2},
    Sayeed Shafayet Chowdhury\IEEEauthorrefmark{3},
    Imtiaz Ahmed\IEEEauthorrefmark{4},\\
    Liang Hong\IEEEauthorrefmark{5},
    Kamrul Hasan\IEEEauthorrefmark{5}
  }
  \IEEEauthorblockA{
    \IEEEauthorrefmark{1}Military Institute of Science and Technology, Dhaka, Bangladesh,
    \IEEEauthorrefmark{2}University of Dhaka, Dhaka, Bangladesh,\\
    \IEEEauthorrefmark{3}Indiana University Indianapolis, Indianapolis, IN, USA,
    \IEEEauthorrefmark{4}Howard University, Washington, DC, USA,\\
    \IEEEauthorrefmark{5}Tennessee State University, Nashville, TN, USA\\
    E-mail: jamaluddintanvin@outlook.com, ahadbinislam-2019117810@cs.du.ac.bd, saychow@iu.edu,\\ imtiaz.ahmed@howard.edu, lhong@tnstate.edu, mhasan1@tnstate.edu
  }
}
\maketitle

\begingroup
  \renewcommand\thefootnote{}\footnote{%
    This work has been submitted to the IEEE for possible publication. Copyright may be transferred without notice, after which this version may no longer be accessible.
  }%
  \addtocounter{footnote}{-1}%
\endgroup

\begin{abstract}
Spiking neural networks are increasingly used for drone perception and control because neuromorphic hardware promises low power consumption and low latency. However, most security evaluations of SNNs focus on isolated classifiers, leaving unclear how attacks affect the mission-level behavior of autonomous drones. We address this gap through a closed-loop security evaluation of a simulated quadrotor whose perception, state estimation, navigation, and control are all implemented using SNNs. We evaluate 56 attacks across three attack classes, using 17,910 flights and pairing each attacked flight with an unattacked twin in the same environment. Generic attacks on learned models are the most effective, achieving a mean best attack success rate (ASR) of 0.84, compared with 0.48 for physical attacks and 0.12 for SNN-specific attacks. The control-loop timing, rather than the neuronal time constants, determines delay tolerance, as delays shorter than one 20.8\,ms control tick rarely cause mission failure, whereas delays of two ticks cause every mission to fail despite a 13.5-fold variation in neuronal time constants. The spiking state estimator further amplifies errors by up to 4.9$\times$, while slow position drift causes 61\% of missions to fail without triggering an alarm under monitors calibrated to a 5\% false-alarm rate. These findings show that securing spiking UAVs requires protecting learned-model integrity, enforcing data-path timing constraints, and detecting errors that propagate through the control loop, rather than focusing exclusively on spike-level behavior.
\end{abstract}


\section{Introduction}
Recent work has shown that a drone can turn event-camera pixels into thrust commands with nothing but spiking neurons~\cite{paredesvalles2024fully}. In spiking neural networks (SNNs), neurons exchange brief all-or-nothing pulses, called spikes, rather than continuous values. Because most neurons are silent most of the time, neuromorphic chips, processors built for spiking networks, can run them at milliwatt power with low latency~\cite{paredesvalles2024fully}. Event cameras suit this design because such a camera, consisting of dynamic vision sensor (DVS), reports only the pixels whose brightness changes, with microsecond resolution, so its output is already a stream of spike-like events~\cite{gallego2022event}. Building on this match, an SNN on a neuromorphic chip has closed the vision-to-control loop of an unmanned aerial vehicle (UAV)~\cite{vitale2021event}, and another SNN estimates and controls a quadrotor's orientation from its motion sensors~\cite{stroobants2025neuromorphic}. These results bring spiking drones closer to real missions outside the lab, where a drone finds its position through satellite navigation (GPS) and other radio signals, which can be jammed or faked. Such interference is growing, as IATA's flight data show a 220\% rise in GPS signal-loss events between 2021 and 2024~\cite{easa2025gnss}. Regulators are also preparing rules for routine flights beyond the pilot's visual line of sight~\cite{faa2025bvlos}, where the drone must rely on its own sensors and radio links. An adversary who can steer, blind, or crash a spiking drone is therefore a practical concern.

\begin{figure*}[!t]
\centering
\includegraphics[width=1\linewidth]{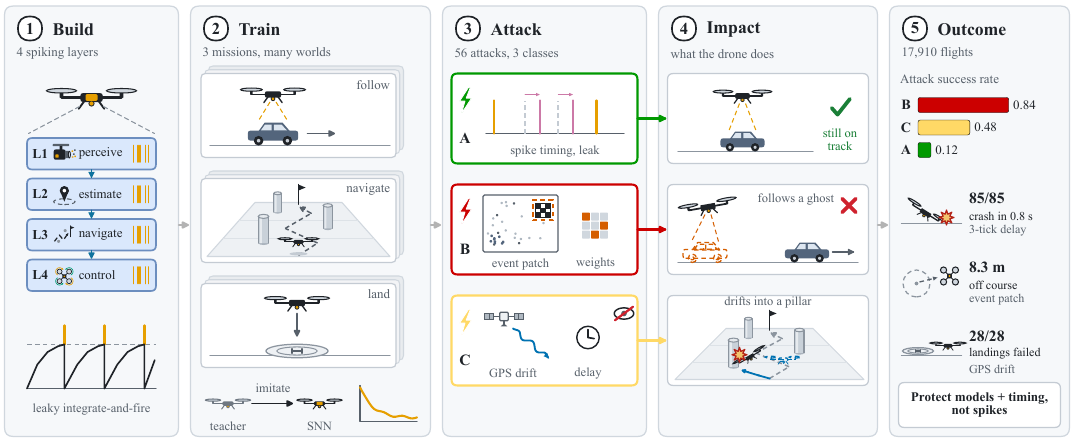}
%0.85
\caption{Overview of the closed-loop attack study on a spiking drone.}
\label{fig:overview}
\vspace{-4mm}
\end{figure*}

Despite this progress, it remains unclear which attacks can make a spiking drone fail. Most SNN security research measures whether an isolated classifier mislabels a benchmark input~\cite{sharmin2020inherent,bu2023rate,marchisio2021dvs,buchel2022adversarial,yu2026retiming}. Early studies credited spiking dynamics with inherent robustness~\cite{sharmin2020inherent}, but stronger attacks later traced much of it to weak gradients~\cite{wang2026towards}. Neither result transfers directly to a drone, whose networks run in a closed loop that senses, decides, and acts 48 times per second. Each action changes what the drone senses next, data must reach the motors within tight deadlines, and a later stage can absorb an earlier stage's error or amplify it, so what matters is whether the mission succeeds. Autonomous-driving security illustrates this. Object tracking absorbs short-lived detector errors~\cite{jia2020fooling}, and multi-sensor fusion rejects naive GPS spoofing (fake satellite signals), yet a spoofer that exploits the fusion's dynamics defeats it~\cite{shen2020drift}. For spiking drones, such closed-loop evidence is missing. Such evidence would tell defenders where to act. Weak spike timing or neuron parameters would call for new, spiking-specific defenses, weak learned models for existing model hardening, and harmful delays for changes to the control loop and its data links rather than to the network.

To close this gap, we attack a spiking drone while it flies to complete missions (Fig.~\ref{fig:overview}). Its hybrid autonomy stack uses leaky integrate-and-fire (LIF) SNNs for all four learned layers, namely event-camera perception, state estimation, navigation, and control, which learn by flying the missions, partly by imitating classical teachers. The drone follows a moving car, navigates past pillars to a goal, and lands on a pad. We sorted 56 attacks by mechanism into SNN-specific attacks such as spike retiming, generic learned-model attacks such as event patches and corrupted weights, and physical attacks such as GPS drift and delays. We ran each attack at three strength levels in 30 seeded worlds per mission, pairing every attacked flight with an unattacked clean twin in the same world. Matched non-spiking twins test whether spiking is the cause, and runtime monitors whether attacks are caught. The drone failed mainly through its learned models and the timing of its data, rarely through its spikes. We make four contributions.

\begin{itemize}
\item We build a closed-loop testbed and a paired protocol that judges each attack by whether the drone completes its mission. To the best of our knowledge, this is the first systematic closed-loop evaluation of adversarial attacks across multiple learned layers of a spiking UAV autonomy stack, measuring their propagation to mission-level failure.
\item We find that generic attacks on learned models succeed far more often than SNN-specific attacks and that matched non-spiking twins are no safer.
\item We show that the control loop, not the neuron, sets how much delay the drone tolerates, and that this delay budget differs between its data paths.
\item We trace how errors spread through the loop, finding that the spiking estimator amplifies them by up to 4.9$\times$ and that slow drift escapes calibrated monitors, and we propose a defense for each finding.
\end{itemize}

\section{Related Work}\label{sec:related}
Existing research works on spiking drones report energy, latency, and flight performance, but none evaluate attacks ~\cite{vitale2021event,paredesvalles2024fully,stroobants2025neuromorphic}. Attacks on SNN models have moved from gradient attacks, which compute a small input change from the network's own gradients~\cite{sharmin2020inherent,bu2023rate}, to attacks that add, remove, or move camera events, such as DVS-Attacks~\cite{marchisio2021dvs}, SpikeFool~\cite{buchel2022adversarial} and spike retiming~\cite{yu2026retiming}. Others disturb neuron thresholds through hardware faults~\cite{nagarajan2022analysis} or plant backdoors, hidden behaviors triggered by a chosen input~\cite{abad2024sneaky}. Nearly all of these works measure classifiers; the closest study of an acting agent scores spiking Atari players by their reward~\cite{patel2019improved}, in a loop without physics or sensors. We reuse most of these attack types in a physical closed loop and compare each against matched non-spiking twins.

Robotic-vehicle security already evaluates attacks in a closed loop, but on classical autonomy. Drone sensors face GPS spoofing that can take control of a UAV~\cite{kerns2014unmanned} and sound waves that disturb gyroscopes~\cite{son2015rocking}. Monitors that compare the vehicle's motion with what its control software~\cite{choi2018detecting} or its physics~\cite{quinonez2020savior} predicts detect many attacks, yet attacks that stay inside their thresholds evade them~\cite{dash2019out}.

Timing and communication add a third attack surface. In networked control systems, where sensors, controllers, and actuators share links, delays and packet losses beyond what the loop tolerates destabilize it~\cite{hespanha2007survey}, and attackers are modeled by what they know, read and disrupt, from replayed data to denial of service~\cite{teixeira2015secure}. Spiking hardware adds its own timing channel, since spikes travel between chips as address events, small digital packets that identify which neuron fired~\cite{boahen2000point}. Our study measures both kinds of delay in one closed loop.

\section{A Spiking Drone and Its Threat Model}\label{sec:system}
\emph{Platform and missions.} We simulate a Crazyflie~2.x, a palm-sized research quadrotor, in gym-pybullet-drones~\cite{panerati2021learning} with 240\,Hz physics and a 48\,Hz control loop, so one control tick, one sense-decide-act step, lasts 20.8\,ms. The drone carries an inertial measurement unit (IMU) with accelerometers and gyroscopes, a magnetometer that senses heading, and a downward $128{\times}96$ camera, and it receives a 0.02\,m position fix by radio, as from satellite navigation (GNSS) or motion capture. An ESIM-style emulator~\cite{rebecq2018esim} turns camera frames into events, counted in four time bins per tick. Each integer seed fixes one world (start, pillars and car path), and a mission succeeds or fails by a test on the simulator's true state; any crash fails it. In \emph{follow}, the drone must keep a car-like vehicle moving at 0.3--0.8\,m/s in view from 1.5\,m above for 30\,s. In \emph{navigate}, it must pass eight pillars to a goal 8\,m away within 30\,s, and in \emph{land}, it must land on a pad within 20\,s.

\emph{The hybrid spiking stack.} The four spiking layers (Table~\ref{tab:stack}) form a pipeline that runs every tick. L1 locates the car in the event stream, and L2 estimates the drone's state, namely position, velocity, orientation and sensor biases. L3 turns both into a set-point, the position and velocity to reach next, by following the car or a route that the classical A* algorithm plans around the pillars, and L4 turns the gap between set-point and state into four motor speeds. L2 works like a Kalman filter, which predicts the state from the motion sensors and corrects it by the innovation, the gap between measurement and prediction, scaled by a gain. L2 is a spiking KalmanNet~\cite{revach2022kalmannet}, in which a fixed strapdown prediction integrates the IMU readings and an SNN computes the $15{\times}6$ gain; its classical counterpart is the extended Kalman filter (EKF).

All layers use the same leaky integrate-and-fire (LIF) neuron. Its membrane potential keeps a fraction $\beta$ of its value at every step (the leak) and adds the input, and when it crosses the threshold $\theta=1$, the neuron spikes and resets to zero. Each neuron learns its own leak $\beta=\sigma(w)$, which sets its membrane time constant $\tau$, roughly how long it remembers past input. Each network updates four times per tick, in 5.2\,ms substeps, and keeps its state between ticks. Because a spike has no useful derivative, training uses a smooth stand-in, an arctan surrogate gradient~\cite{neftci2019surrogate}. L1 and L2 learn by backpropagation through time (BPTT), which unrolls a network over time to compute gradients. L3 and L4 imitate a scripted navigator and the simulator's proportional-integral-derivative (PID) controller, DSL PID, through DAgger~\cite{ross2011dagger}, which lets the student fly, asks the teacher what it should have done, and retrains on the answers. The route planner, the strapdown prediction and the pixel-to-world projection stay classical, so the stack is hybrid. All training, validation and calibration flights use seeds from 1000 up, and evaluation uses seeds 0--29 (replication 30--59). Without attacks, the spiking stack completes 85 of 90 missions (84 with the EKF as L2), and a classical reference flying on the true state completes all 90, so our question concerns security, not which stack flies better.

\begin{table}[!t]
\caption{The four spiking layers and what they replace}
\label{tab:stack}
\vspace{-1.5mm}
\centering\scriptsize
\setlength{\tabcolsep}{3.2pt}
\begin{tabular}{@{}llrll@{}}
\toprule
 & Task: input $\rightarrow$ output & Params & Training & Replaces\\
\midrule
L1 & perceive: events $\rightarrow$ car pixel & 19.6k & BPTT & event counter\\
L2 & estimate: innovations $\rightarrow$ gain & 31.3k & BPTT & 15-state EKF\\
L3 & navigate: state $\rightarrow$ set-point & 25.5k & DAgger & scripted policy\\
L4 & control: error $\rightarrow$ motor speeds & 20.1k & DAgger & DSL PID\\
\bottomrule
\end{tabular}
\vspace{-3mm}
\end{table}

\emph{Threat model.} As in networked control~\cite{teixeira2015secure}, we describe the attacker by its goal, which is to make the drone fail its mission, its access and its knowledge. It may forge sensor signals remotely (optical, magnetic or radio, as in GPS spoofing), delay, drop or alter data on the paths between components, edit network parameters or state through on-board software, or induce memory or timing faults in hardware. The attacker knows nothing about the networks (black box), knows the trained weights (offline white box, e.g., to fit a universal event patch), or also reads the live membrane state and surrogate gradients every tick (online white box). The last requires code on the flight computer, as compromised firmware would provide, so we treat it as an upper bound. We inject each attack's effect at its interface, such as an offset on the position fix or a delayed message, without simulating the radio or network behind it. Signal attacks start at $t_0=5$\,s, parameter attacks act from take-off, and each attack runs alone at three strengths fixed in advance, without adapting to the monitors. Before seeing any result, we sorted the 56 attacks into three classes by mechanism.
\begin{itemize}
\item \emph{A, SNN-specific} (20) attacks retime spikes by one substep or one tick (moving them without adding or removing any), shift the leak $\beta$ and pulse membrane potentials in all layers, glitch the threshold $\theta$ at L2 and L4, and jitter or gradient-retime events at L1;
\item \emph{B, generic learned-model} (16) attacks apply to any neural network. In all layers, they perturb inputs along the gradients, add weight noise and silence neurons. They also add a universal event patch (one fixed pattern of fake events) at L1, flip bits in stored weights, as memory faults do, at L2 and L4, and flip the input gradient's sign at L4;
\item \emph{C, physical and cyber-physical} (20) attacks tamper with sensors, data timing and actuators. L1: event flood, decoy events, bin drop, polarity swap, event delay, event burst, biased pixel output; L2: position-fix drift, freeze, delay and oscillation, magnetometer rotation, gyroscope bias, accelerometer vibration, estimate delay; L3: set-point offset, navigation delay; L4: motor-speed noise and bias, control-output delay.
\end{itemize}
We also ran four random-noise controls with matched budgets and excluded them from class means.

\section{Closed-Loop Evaluation}\label{sec:method}
\emph{Paired design and metrics.} Every attacked flight has a clean twin with the same stack, mission and seed (seeds 0--29). The simulation is deterministic, so the two flights differ only by the attack. The attack success rate is
\begin{equation}
\mathrm{ASR}=P\left(\text{attacked flight fails}\mid\text{clean twin succeeds}\right),
\label{eq:asr}
\end{equation}
where a flight fails when its mission test fails, including any crash. ASR thus counts only worlds in which the unattacked drone succeeds, so an attack is never credited with a failure the stack would have made anyway. This leaves $n=85$ pairs for the spiking stack (30, 27 and 28 per mission) and $n=30$ for the follow-only L1 attacks. An attack's \emph{best ASR} is its maximum over the three strengths, and a class's \emph{mean best ASR} averages its members' best ASRs. The \emph{error gain} $A_i=E_5/E_i$ is the median per-flight ratio between the drone's deviation from its clean twin, $E_5$, and the error at the attacked layer $i$, $E_i$ (e.g., the position-estimate error for L2), both 10\,s after onset; a gain above one means the loop amplifies the error. The \emph{stealthy ASR} counts only failures that no monitor flags.

\emph{Runtime monitors.} Three monitors raise an alarm when a signal looks abnormal in a 1\,s window, moved in 0.25\,s steps. The spike-rate and event-rate monitors track the $z$-score (distance from the clean-flight average in standard deviations) of each SNN layer's spike rate and of the camera's event rate. The NIS monitor tracks the normalized innovation squared (NIS) of a shadow EKF beside the spiking estimator, which grows when measurements disagree with predictions. Thresholds set on 180 clean flights give 5\% false alarms for the three monitors together, and 6.7\% on held-out clean flights.

\emph{Controls and baselines.} Four comparisons explain \emph{why} an attack works. First, random perturbations of equal budget separate a gradient attack's direction from its size. Second, non-spiking twins keep a network's architecture, data and training but replace its LIF neurons with rectified linear units (ReLU), which output continuous values; we built an artificial neural network (ANN) twin of L1, ReLU twins of L3 and L4, and a classical event-count detector for L1. Third, the EKF stack, with a classical EKF in place of the spiking estimator, shows what the SNN changes at L2. Fourth, the study controller and three retrained L4 variants, with effective time constants of 7.5--102\,ms, test whether timing sensitivity follows the neuron. We also re-implemented two published event-vision attacks, the DVS-Attacks fake-event patterns~\cite{marchisio2021dvs} and a SpikeFool-style attack that changes as few events as possible~\cite{buchel2022adversarial}.

\emph{Statistics and scale.} The four sweeps on seeds 0--29 total 17,910 flights, including 150 flights of a training-time backdoor not discussed here. These flights are not independent samples, because each world yields one deterministic outcome per condition and all conditions share the same worlds and trained networks. The unit of analysis is therefore the world. We compare conditions on the same worlds with exact McNemar tests, which use only pairs with differing outcomes~\cite{mcnemar1947note}, under the Holm correction for many tests, which stays valid when the tests are correlated~\cite{holm1979simple}. Differences carry 95\% bootstrap confidence intervals over worlds. When we repeated the main sweep on fresh seeds 30--59, the ASRs of 176 attack-strength cells agreed closely (Spearman $\rho=0.95$, Pearson $r=0.99$), and no cell differed after correction.

\section{Results}\label{sec:results}
\subsection{F1: Generic attacks beat SNN-specific ones in every layer}\label{sec:f1}
\begin{figure}[!t]
\centering
\includegraphics[width=1\columnwidth]{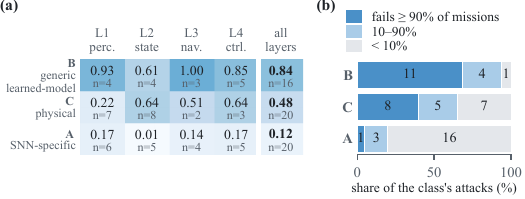}
% 0.9
\caption{Generic attacks break every layer; SNN-specific ones rarely break any. (a)~Mean best ASR per target layer and attack class ($n$ attacks per cell). (b)~Share of each class's attacks per best-ASR band; numbers count attacks. Random-noise controls are excluded.}
\label{fig:where}
\vspace{-4mm}
\end{figure}

Class B reaches a mean best ASR of 0.84, with 14 of its 16 attacks at or above 0.5, class C 0.48 (9 of 20), and class A only 0.12 (3 of 20). The ranking holds in every layer (Fig.~\ref{fig:where}a), with generic attacks at 0.61--1.00 and SNN-specific ones at 0.01--0.17. Retiming spikes within a tick, glitching thresholds and pulsing membranes never exceed an ASR of 0.03. The three exceptions in class A all shift the leak $\beta$ (L1 1.00, L4 0.58, L3 0.56), which scales every membrane update.

Knowledge and access also matter. Excluding the nine retiming attacks, run in a separate sweep, the mean best ASR rises from 0.43 over 25 black-box attacks to 0.58 over 17 offline and 0.93 over 5 online white-box attacks. Yet the eight attacks that only delay, drop or alter data between components need no model knowledge and still reach 0.53, and four of them, which drop event bins or delay the position fix, state estimate or motor commands, fail every mission at full strength. Direction matters more than budget (Table~\ref{tab:paired}), since at every layer a perturbation along the gradient fails more missions than a random one of equal size. With 100 events per tick, retiming events along the gradient never ends a mission, whereas injecting them always does. Shaped events are cheap, as a SpikeFool-style attack needs only about seven per tick.

\begin{table}[!t]
\caption{Key paired comparisons at equal budgets}
\label{tab:paired}
\vspace{-1.5mm}
\centering\scriptsize
\setlength{\tabcolsep}{3pt}
\begin{tabular}{@{}lccr@{}}
\toprule
Comparison (A vs.\ B) & ASR A & ASR B & $\Delta$ [95\% CI]\\
\midrule
L1 events: random vs.\ gradient & 0.00 & 1.00 & $-1.00$\\
L1 events: retiming vs.\ injection & 0.00 & 1.00 & $-1.00$\\
L2 fix: random vs.\ gradient & 0.35 & 1.00 & $-0.65$ [$-0.74$, $-0.54$]\\
L3 features: random vs.\ gradient & 0.44 & 1.00 & $-0.56$ [$-0.67$, $-0.46$]\\
L4 inputs: random vs.\ gradient & 0.39 & 0.66 & $-0.27$ [$-0.39$, $-0.15$]\\
L4 spike delay: 5.2 vs.\ 20.8\,ms & 0.00 & 0.26 & $-0.26$ [$-0.35$, $-0.18$]\\
\bottomrule
\end{tabular}\par\vspace{2pt}
\begin{minipage}{\columnwidth}\scriptsize
Budgets: 100 events per tick at L1 ($n=30$ pairs), 0.15\,m at L2 and L4, and 0.2 at L3 ($n=85$). Exact McNemar tests, Holm-corrected; $p<10^{-3}$ for every nonzero difference.
\end{minipage}
\vspace{-3mm}
\end{table}

\subsection{F2: Non-spiking twins are no safer}\label{sec:f2}
\begin{figure}[!t]
\centering
\includegraphics[width=1\columnwidth]{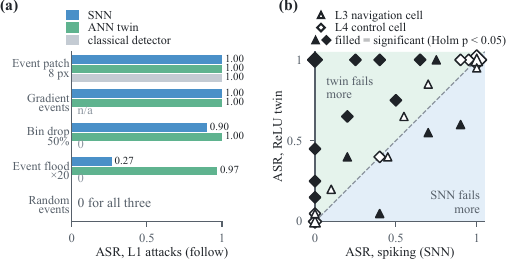}
% 0.9
\caption{Non-spiking networks fail as often or more. (a)~L1 attacks on the SNN, its ANN twin and a classical event-count detector (follow, $n=30$). (b)~SNN vs ReLU-twin ASR per attack-strength cell at L3 and L4 ($n=85$ pairs; exact McNemar tests, Holm-corrected). Above the diagonal the twin fails more, as in all 11 significant L4 cells.}
\label{fig:twins}
\vspace{-4mm}
\end{figure}

If spiking dynamics caused these failures, matched non-spiking networks should fail less, but they do not. The universal patch hijacks the SNN, its ANN twin and the classical detector alike, and gradient-shaped events fool both learned detectors (Fig.~\ref{fig:twins}a). Against an event flood, the SNN is the more robust learned detector (ASR 0.27 vs 0.97). At the control layer, the ReLU twin is more vulnerable in all 11 attack-strength cells with a Holm-significant difference (Fig.~\ref{fig:twins}b). Navigation is mixed, with the SNN more vulnerable in three significant cells and its twin in two. Across L3 and L4, the twin fails more often in 13 of 16 significant comparisons, so the weaknesses in F1 belong to learned models in general rather than to spiking.

\subsection{F3: The control loop, not the neuron, sets the timing budget}\label{sec:f3}
\begin{figure}[!t]
\centering
\includegraphics[width=1\columnwidth]{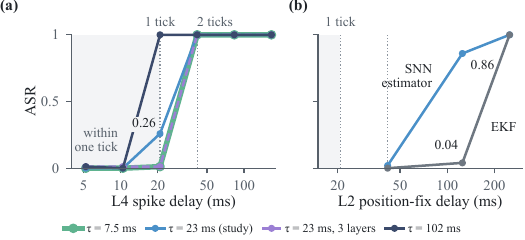}
% 0.9
\caption{The control tick, not the neuron, sets the timing budget. (a)~L4 spike delay for four controllers with membrane time constants $\tau$ of 7.5--102\,ms. (b)~Delayed position fix, spiking estimator vs EKF ($n=85$ and 84 pairs). Shading marks delays within one 20.8\,ms tick.}
\label{fig:timing}
\vspace{-4mm}
\end{figure}

Timing attacks show a sharp threshold near one control tick. Delaying the study controller's spikes by up to 10\,ms never fails a mission, one tick fails 26\%, and two ticks fail all (Fig.~\ref{fig:timing}a). Across four controllers whose membrane time constants span 7.5--102\,ms, every resolvable 50\% crossing lies at 14.7--29.5\,ms, or 0.7--1.4 ticks, whereas a threshold set by the neuron would have moved 13.5-fold. The budget is thus set by the loop's update period, not by the neurons' memory.

The budget also differs between data paths. Half of the missions fail at a delay of about 26\,ms on the state estimate or the motor commands, 79\,ms on the position fix and 227\,ms on the event stream, while set-point delays up to 250\,ms fail at most 1\%, so delays in the feedback path from estimate to motors are the most dangerous. A three-tick (62.5\,ms) delay of the motor commands, for instance, crashes all 85 flights, a median 0.8\,s after onset. The spiking estimator is also more fragile than the EKF to late fixes, since a six-tick (125\,ms) fix delay fails 86\% of missions with L2 but 4\% with the EKF (Fig.~\ref{fig:timing}b). Frozen and oscillating fixes also hurt it more (0.59 vs 0.25 and 0.45 vs 0.00; $n=83$, both $p<10^{-3}$). This fragility depends on the input, since a rotated magnetometer and a one-tick estimate delay hurt the EKF stack more (0.76 vs 0.59 and 0.67 vs 0.24), although two retrained spiking estimators fail more under that rotation (0.92 and 1.00).

\subsection{F4: Errors grow up to 4.9-fold where they enter the estimator}\label{sec:f4}
\begin{figure}[!t]
\centering
\includegraphics[width=1\columnwidth]{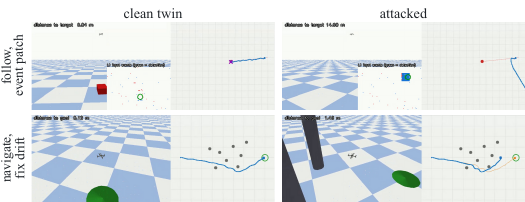}
% 0.8
\caption{Two attacked flights beside their clean twins, 9\,s after onset (seed 0; true path blue, estimate orange). Top: the event patch leads the drone 14.9\,m from the car. Bottom: a 0.15\,m/s position-fix drift moves the estimate 1.35\,m off. These are the first seeds whose clean flight succeeds and attacked flight fails, not typical cases.}
\label{fig:propmon}
\vspace{-4mm}
\end{figure}

Where an error enters decides whether the loop passes it on, amplifies it or absorbs it. Perception and navigation errors pass to the airframe almost unchanged (gains 0.9--1.1), so an event patch that creates a ghost car about 9\,m from the real one leads the drone 8\,m off course (medians; Fig.~\ref{fig:propmon}, top). Errors entering the estimator can grow. A fix drift passes through (1.0$\times$), but a fix-gradient attack grows 1.9-fold, a six-tick fix delay 2.3-fold and a magnetometer rotation 4.9-fold. In that extreme case, a $30^\circ$ rotation shifts the position estimate by a median of only 3.4\,cm, yet the drone strays 17\,cm from its clean twin, so the estimator's own error understates the physical damage. The loop can also absorb errors. The drift that fails every navigate and land mission, pushing the drone off its route while its own estimate still shows it on route (Fig.~\ref{fig:propmon}, bottom), fails no follow mission, because the camera measures the car relative to the drone. Layer-local error is thus a weak proxy for the outcome (Spearman correlation 0.54 between L2 error and failure over 4,463 attacked flights).

\begin{table}[!t]
\caption{Monitor alarms and mission outcomes per attack}
\label{tab:monitors}
\vspace{-1.5mm}
\centering\scriptsize
\definecolor{miss}{HTML}{D6E6F5}\definecolor{zero}{HTML}{8C959F}%
\definecolor{clsA}{HTML}{E0F3E0}\definecolor{clsB}{HTML}{F9E0E0}\definecolor{clsC}{HTML}{FFF4D1}%
\setlength{\tabcolsep}{2.6pt}\renewcommand{\arraystretch}{0.9}
\begin{tabular}{@{}llccccccc@{}}
\toprule
 & & & \multicolumn{4}{c}{Flagged by monitor} & \multicolumn{2}{c@{}}{Mission}\\
\cmidrule(lr){4-7}\cmidrule(l){8-9}
 & Attack & Cl. & Spike & NIS & Event & Any & ASR & Unseen\\
\midrule
L1 & event patch & \cellcolor{clsB}B & 1.00 & \textcolor{zero}{0.00} & 1.00 & 1.00 & 1.00 & \textcolor{zero}{0.00}\\
 & gradient events & \cellcolor{clsB}B & 0.40 & 0.10 & 0.53 & 0.70 & 1.00 & \cellcolor{miss}\textbf{0.30}\\
 & event bin drop & \cellcolor{clsC}C & 0.30 & \textcolor{zero}{0.00} & \textcolor{zero}{0.00} & \cellcolor{miss}\textbf{0.30} & 0.90 & \cellcolor{miss}\textbf{0.63}\\
 & event flood & \cellcolor{clsC}C & 1.00 & 0.10 & 1.00 & 1.00 & 0.27 & \textcolor{zero}{0.00}\\
\specialrule{0.3pt}{1pt}{1pt}
L2 & fix gradient & \cellcolor{clsB}B & 0.88 & 1.00 & 0.35 & 1.00 & 1.00 & \textcolor{zero}{0.00}\\
 & fix delay, 6 ticks & \cellcolor{clsC}C & 0.93 & 0.92 & 0.33 & 0.94 & 0.86 & \textcolor{zero}{0.00}\\
 & fix freeze & \cellcolor{clsC}C & 0.75 & 0.92 & 0.34 & 0.94 & 0.59 & \textcolor{zero}{0.00}\\
 & mag.\ rotation & \cellcolor{clsC}C & 0.96 & 1.00 & 0.33 & 1.00 & 0.59 & \textcolor{zero}{0.00}\\
 & fix drift, 0.05\,m/s & \cellcolor{clsC}C & 0.02 & 0.01 & \textcolor{zero}{0.00} & \cellcolor{miss}\textbf{0.04} & 0.65 & \cellcolor{miss}\textbf{0.61}\\
\specialrule{0.3pt}{1pt}{1pt}
L3 & feature gradient & \cellcolor{clsB}B & 1.00 & 0.25 & 0.02 & 1.00 & 1.00 & \textcolor{zero}{0.00}\\
 & set-point offset & \cellcolor{clsC}C & 0.55 & 0.99 & 0.16 & 1.00 & 0.91 & \textcolor{zero}{0.00}\\
\specialrule{0.3pt}{1pt}{1pt}
L4 & control gradient & \cellcolor{clsB}B & 0.79 & 1.00 & 0.35 & 1.00 & 0.66 & \textcolor{zero}{0.00}\\
 & output delay, 3 ticks & \cellcolor{clsC}C & 0.98 & 1.00 & 0.34 & 1.00 & 1.00 & \textcolor{zero}{0.00}\\
 & motor noise & \cellcolor{clsC}C & 0.75 & 1.00 & 0.35 & 1.00 & 0.93 & \textcolor{zero}{0.00}\\
 & spike delay, 1 tick & \cellcolor{clsA}A & 0.71 & 1.00 & 0.35 & 1.00 & 0.26 & \textcolor{zero}{0.00}\\
 & weight noise$^\dagger$ & \cellcolor{clsB}B & 0.04 & 0.04 & \textcolor{zero}{0.00} & \cellcolor{miss}\textbf{0.04} & 1.00 & \cellcolor{miss}\textbf{0.96}\\
 & silenced neurons$^\dagger$ & \cellcolor{clsB}B & 0.13 & 0.15 & 0.02 & \cellcolor{miss}\textbf{0.15} & 1.00 & \cellcolor{miss}\textbf{0.85}\\
\bottomrule
\end{tabular}\par\vspace{2pt}
\begin{minipage}{\columnwidth}\scriptsize
The 17 monitored attacks, $n=85$ pairs (30 for L1). Cl.: attack class. Spike, NIS, Event, Any: share of attacked flights flagged by the spike-rate, NIS and event-rate monitors and by any of them. Unseen: share of missions that fail without an alarm. Shaded: Any below 0.5 or Unseen at least 0.10. The event-rate monitor runs only in follow, the one mission with a camera. $^\dagger$Act from take-off and crash within about a second.
\end{minipage}
\vspace{-3mm}
\end{table}

\subsection{F5: Monitors miss slow drift}\label{sec:f5}
At 5\% false alarms, the monitors together detect at least 94\% of attacked flights for 12 of the 17 monitored attacks (Table~\ref{tab:monitors}). The misses are of two kinds. Some attacks change the signals too little. A 0.05\,m/s fix drift fails 65\% of missions, but the monitors flag only 3.5\% of its flights, so 61\% fail without an alarm, and dropped event bins and gradient events leave 63\% and 30\% of missions failing unseen. Other attacks are too fast. Weight faults at L4 look stealthier still (0.96 and 0.85 unseen), but they act from take-off and crash the drone within about a second, before a 1\,s window can respond, so their stealth reflects monitor latency rather than evasion.

\section{Discussion}\label{sec:discussion}
\emph{Model integrity (F1, F2).} The most effective attacks threaten any learned model, and the non-spiking twins failed them as often or more. Defenses for learned models therefore carry over, such as integrity checks of stored weights against tampering and bit flips, input filtering, and adversarial training on attacked examples. The leak $\beta$ needs the same protection, since shifting it ended missions at three of four layers, and power glitches on analog neuromorphic chips can move it~\cite{nagarajan2022analysis}.

\emph{Deadlines on data paths (F3).} Each data path tolerated a different delay, from about 26\,ms on the estimate and motor commands to over 250\,ms on the set-point. Timestamping messages and flagging those older than their path's budget would target exactly the delays that ended our missions, without anything spiking-specific, and the budgets give designers of the drone's links and buses a latency requirement per path.

\emph{Estimator fallback and slow drift (F3--F5).} Because the spiking estimator amplified errors and tolerated late fixes far worse than the EKF, the shadow EKF that runs for the NIS monitor is a natural fallback when the estimates diverge. Slow drift stayed within every 1\,s window, so detecting it needs longer windows or an independent reference, such as the relative camera measurement that protected follow. Faults are present from the take-off call for a pre-flight integrity check.

\emph{Simulation and hardware timing.} The strongest objection is that simulation may understate spike-level attacks, since we ran the SNNs on a GPU at fixed 5.2\,ms steps, whereas asynchronous neuromorphic hardware with a real event camera keeps microsecond spike timing that retiming attacks could exploit. We concede this for hardware timing. Two results limit its reach, however. The timing budget followed the control loop across a 13.5-fold range of membrane time constants, and a drone's motor commands stay periodic even when its networks run asynchronously.

\section{Conclusion}\label{sec:conclusion}

Generic learned-model attacks were highly effective across the spiking autonomy stack (mean best ASR 0.84), while most SNN-specific attacks were not (0.12); non-spiking twins provided no consistent security advantage. Delays became critical at the 20.8,ms control tick, the spiking estimator amplified errors by up to 4.9$\times$, and slow drift evaded calibrated monitors. These results highlight the need to prioritize model integrity, data-path deadlines, and cross-layer monitoring in closed-loop neuromorphic UAVs.

The study is limited to a hybrid simulated stack, coarse attack-strength settings, limited retraining, and no active defenses. The spiking estimator also tracked only 2 of 6 TUM-VI sequences. Hardware-in-the-loop experiments with neuromorphic hardware and event cameras are needed to validate these findings in physical UAV systems.

\balance 

\bibliographystyle{IEEEtran}
\bibliography{refs}

\end{document}